\documentclass[a4paper,11pt]{article}
\usepackage{indentfirst,latexsym,bm,color}
\usepackage{amsmath,amssymb,amsfonts}
\usepackage{amsthm} 
\usepackage[top=1in,left=1in,right=1in]{geometry}

\usepackage{booktabs}
\newtheorem{theorem}{Theorem}
\newtheorem{proposition}{Proposition}
\newtheorem{lemma}{Lemma}
\newtheorem{corollary}{Corollary}

\newtheorem{example}{Example}
\newtheorem{remark}{Remark}
\newcommand{\C}{\mathbb C}
\newcommand{\normd}[1]{\left\lVert #1\right\rVert_{\diamond}}
\newcommand{\normone}[1]{\left\lVert #1\right\rVert_{1}}
\newcommand{\M}{\mathsf M}

\newcommand{\tr}{\operatorname{tr}}
\newcommand{\Tr}{\operatorname{Tr}}

\newcommand{\ran}{\operatorname{ran}}

\newcommand{\Ad}{\operatorname{Ad}}
\newcommand{\T}{\mathsf T}
\newcommand{\cV}{\mathcal V}
\newcommand{\cH}{\mathcal H}
\newcommand{\cS}{\mathcal S}
\newcommand{\norm}[1]{\left\lVert#1\right\rVert}
\newcommand{\ip}[2]{\left\langle#1,#2\right\rangle}
\newcommand{\eps}{\varepsilon}
\begin{document}
\title{The Inverses of Positive Trace-preserving Maps\\
and Their Operational Costs
\thanks{ This work was supported by NSF of
China (Nos: 11671242,12601235) and Nature Science Basic Research Plan in Shaanxi Province of China (No: 
2026JC-YBMS-0023)}}
\author{Yuan Li,$^a$\thanks{ Corresponding author:
 liyuan0401@aliyun.com}      \ \ \ Shuaijie Wang$^b$\thanks{E-mail address:  wangshuaijie@xidian.edu.cn}}
\date{} \maketitle\begin{center}
\begin{minipage}{16cm}
{ \small $$    \ \ \ a.   \ School \ of \ Mathematics \ and \
statistics,\ Shaanxi \ Normal \ University, $$ $$ Xi'an,\
710062,\ China. $$ }{\small$$ b\ \ \   \ School \ of \ Mathematics \ and \
statistics, \ Xidian \ University, $$ $$\ Xi'an \ 710071,  \ China $$}

\end{minipage}
\end{center}
 \vspace{0.05cm}
\begin{center}
\begin{minipage}{16cm}
{\small {\bf Abstract } For a fixed positive trace-preserving map, we investigate the existence and representations of its positive and completely positive left and right inverses, and study the stability of its completely positive trace-preserving (CPTP) right inverses. A positive constraint operator constructed from the intertwining equations of the adjoint provides a computable spectral gap. When the composition error of a candidate quantum channel is less than this gap, projecting its Kraus operators onto the intertwiner space followed by normalization yields an exact quantum right inverse. As the main operational application, we characterize the diamond-norm geometry over the set of all positive right inverses: the identity and transpose multiplicity spaces contribute with weights one and the logical dimension, respectively. Explicit formulas are obtained for the distance to the family of physical inverses and for the optimal signed-channel simulation cost. \\}
\endabstract
\end{minipage}\vspace{0.10cm}
\begin{minipage}{16cm}
\end{minipage}
\end{center}
\begin{center} \vspace{0.01cm}
\end{center}

\section{Introduction}

Reversibility of quantum channels is a fundamental and special aspect of quantum dynamics, with unitary evolution serving as the most important prototype. Nevertheless, a broader class of reversible quantum channels exists beyond unitary channels, which plays an important role in quantum information processing. Channel reversibility is a fundamental problem in the analysis of quantum systems and has long been an active topic in quantum information theory. A substantial body of work has explored this question, and two milestone results have laid the theoretical foundation for subsequent research.
The first is the Knill-Laflamme quantum error-correction criterion \cite{Knill1997}, which gives a rigorous characterization of reversible quantum channels and forms the theoretical cornerstone of fault-tolerant quantum computation and quantum error correction \cite{Knill2000,Kribs2005,Kribs2006a,Kribs2006b,Choi2006,Beny2007b}.
The second is the Petz recovery map \cite{Suf1}, which can be viewed as the quantum analogue of the classical Bayes theorem. Moreover,
Nayak and Sen described reversible quantum operations by adjoining an ancillary state and applying an isometry \cite{NayakSen}. Due to the extensive applications of reversible channels,
 substantial research has been devoted to exploring the mathematical characterization,
physical implementation, and information-theoretic implications of quantum channels\cite{Li2026, Li2025,Li2025-1,LiNan-1}. In \cite{Li2026-1}, several structural characterizations for right-reversible quantum channels by establishing relations between perfect-encoding channels and dual maps of the underlying right-reversible channels are investigated.

While quantum channels describe the dynamics of quantum states, maps that are not completely positive arise in settings such as entanglement detection, non-Markovian quantum dynamics, and error mitigation.  A bipartite state $\rho$ is entangled if and only if there exists a positive map $\Phi$ for which $(\mathcal{I}_d\otimes\Phi)(\rho)$ fails to be positive. When an open quantum system shares initial correlations with its environment, the evolution of the composite system-environment state can correspond to a non-CPTP map when one considers only the reduced dynamics of the system \cite{Carteret,Pechukas}. Although the physical interpretation of this phenomenon remains a matter of debate and alternative ways of understanding such dynamics have been proposed \cite{A,B}, it can still be useful to study these non-CPTP evolutions directly, so as to understand the reduced dynamics of open quantum systems.

We consider a positive trace-preserving (PTP) map $\Phi:\M_d\to\M_k$ and a completely positive trace-preserving (CPTP) candidate $\Psi:\M_k\to\M_d.$ The right-inverse identity is $\Phi\circ\Psi=\mathcal{I}_k;$ the distinct left-inverse identity is $\Psi\circ\Phi=\mathcal{I}_d.$ A positive map is a mathematical relaxation and need not act physically on a subsystem of an entangled state.
In particular, Busch's stochastic-isometry classification \cite{Busch} yields the identity-transpose decomposition of a stochastic isometry \(\Phi\), which is equivalent to the existence of a PTP left inverse of \(\Phi.\) For Hermitian-preserving and trace-preserving (HPTP) maps, Regula, Takagi, and Gu proved that the optimal signed-channel coefficient cost equals the diamond norm \cite[Thm.~3]{RegulaTakagiGu}.

Approximate inversion raises a structural question: if an encoder nearly inverts a fixed decoder, must it be close to an exact encoder for that same decoder? A small composition error alone cannot settle this question uniformly over decoders.

Our stability question fixes the decoder and asks for an exact right inverse of that same map, lying close to a given approximate right inverse. The intertwiner parametrization of the PTP map used here plays an essential role and differs from that adopted in previous work. The spectral gap hypothesis and the distance to the exact inverse family are explicit parts of the statement. An explicit optimal decomposition of the classified inverse family is given. The proof uses the elementary estimate relating the distance between common-environment Stinespring isometries to the diamond distance, together with a projection onto the kernel of a linear constraint.

The main contributions of this paper are characterizations of the positive and completely positive left and right inverses of the PTP map $\Phi,$ including their representations, and an analysis of the stability of its completely positive trace-preserving (CPTP) right inverses. Relations of the form
\[
\Phi^{\dagger}(A)V=VA\qquad\text{for all } A,
\]
define the intertwiner space and yield a positive semidefinite constraint operator $G_{\Phi}.$ If $\lambda$ is its smallest nonzero eigenvalue and $\eps=\norm{\Phi\circ\Psi-\mathcal{I}_k}_\diamond<\lambda,$ then an exact CPTP right inverse $\Psi_0$ exists and satisfies
\begin{equation}\label{eq:introstability}
\norm{\Psi-\Psi_0}_\diamond\le2\sqrt{\frac{2k\eps}{\lambda}}.
\end{equation}
Theorem~\ref{thm:stability} gives a sharper expression and an explicit construction by orthogonal projection of Kraus operators. The same argument yields a positive lower bound on the best inversion error when the intertwiner space is zero. The gap depends on the fixed map and the chosen projection family; no dimension-independent or gap-independent bound is claimed.

The exponent in~\eqref{eq:introstability} is optimal even for one fixed decoder. Example~\ref{ex:stabilitysharp} gives a channel $\M_3\to\M_2$ whose unique exact CPTP right inverse is $\Psi_0$, together with isometric channels $\Psi_\theta$ satisfying
\begin{align}
\norm{\Phi\circ\Psi_\theta-\mathcal{I}_2}_\diamond&=1-\cos\theta, \  \ \
\norm{\Psi_\theta-\Psi_0}_\diamond=2\sin\theta.
\label{eq:introsharp}
\end{align}
Thus the distance to the exact inverse family can scale as the square root of the composition error.

The operational application concerns all PTP inverses of a fixed PTP map. The identity and transpose blocks are parametrized by positive matrices $\sigma_+$ and $\sigma_-$ whose traces sum to one. We obtain that the diamond distance between two inverses is
\begin{equation}\label{eq:introgeometry}
\norm{\sigma_+-\tau_+}_1+k\norm{\sigma_--\tau_-}_1.
\end{equation}
Writing $p=\tr\sigma_-$, the inverse has diamond norm $1+(k-1)p.$ The same value also constitutes the optimal signed-channel coefficient cost. If the map admits a CPTP right inverse, then the distance to the entire family of physical inverses is exactly \((k+1)p.\)

The remainder of the paper is organized as follows. Section~\ref{sec:prelim} fixes the notation and reviews the necessary background. Section~\ref{sec:cpsections} studies existence criteria and the fundamental structural features of CPTP right inverses of a fixed PTP map \(\Phi:\M_d\to\M_k\) with \(d\geq2.\) Section~\ref{sec:approx} presents the stability theorem for CPTP right inverses of \(\Phi\) together with its constructive form. Section~\ref{sec:positivesections} describes existence criteria and all structural features of PTP right inverses of \(\Phi\). Section~\ref{sec:left} characterizes all PTP and CPTP left inverses of \(\Phi\). Section~\ref{sec:linear} considers existence criteria and all structural features of HPTP left and right inverses of \(\Phi\). Section~\ref{sec:operational} presents diamond-norm formulas and the simulation cost for all PTP right inverses. Section~\ref{sec:examples} illustrates the structural behavior of these inverses through representative examples. Finally, Section~\ref{sec:conclusion} summarizes the main results. The appendices contain further applications and some questions for future investigation.

\section{Preliminaries}\label{sec:prelim}
Let \(\M_{d,k}\) denote the \(\dagger\)-algebra of \(d\times k\) complex matrices with \(d,k\ge 2.\) For a matrix \(B\in\M_{d,k},\) \(B^\dagger\) and \(B^\mathsf{T}\) denote its adjoint (contigulate transpose) and transpose, respectively; \(\operatorname{ran}(B)\) and \(\ker(B)\) are the range and null space of $B.$
Let \(\mathsf H_d\) be the real vector space of \(d\times d\) Hermitian matrices $(A^\dagger=A).$ In particular, for $A\in\mathsf H_d$, we write $A\ge 0$ if $A$ is semi-positive. The positive cone of $\M_d=\M_{d,d}$ is denoted by $\M_d^+.$ We let
\begin{equation}
\mathcal{S}_d=\{\rho\in\M_d^+:\operatorname{tr}\rho=1\}
\end{equation}
denote the set of all density matrices (quantum states), and \(\mathcal{PS}_d\) the set of all pure states on \(\mathbb{C}^d\). The space \(L(\mathcal{H}_1,\mathcal{H}_2)\) consists of all linear operators between finite-dimensional Hilbert spaces \(\mathcal{H}_1\) and \(\mathcal{H}_2\), equipped with the Hilbert-Schmidt inner product \(\langle X,Y\rangle = \operatorname{tr}(X^\dagger Y)\).
If \(\mathcal{M}\subseteq \mathcal{H}_1\) is a subspace and \(A\in L(\mathcal{H}_1),\) then $\mathcal{M}$ is said to reduce $A$ provided \(A(\mathcal{M})\subseteq \mathcal{M}\) and \(A^\dagger(\mathcal{M})\subseteq \mathcal{M}.\) In this case, $A$ is diagonal with respect to the decomposition \(\mathcal{H}_1 = \mathcal{M}\oplus \mathcal{M}^\perp.\)
The norms $\norm{\cdot}_1,$ $\norm{\cdot}_2,$ and $\norm{\cdot}_\infty$ are the trace, Hilbert-Schmidt, and operator norms (the spectral norms). Also, $I_d\in\M_d$ denotes the identity matrix, and $\mathcal{I}_d$ stands for the identity map on $\M_d.$ A linear map $\Phi\colon \M_d\to\M_k$ is said to be
\begin{itemize}
\item \emph{Hermiticity-preserving} (HP) if $\Phi(A)\in\mathsf H_k$ whenever $A\in\mathsf H_d;$
\item \emph{positive} if $\Phi(A)\in\M_k^+$ for every $A\in\M_d^+;$
\item \emph{completely positive} (CP) if $\mathcal{I}_n\otimes\Phi$ is positive for all integers $n\ge 1;$
\item \emph{trace-preserving} (TP) if $\operatorname{tr}\Phi(A)=\operatorname{tr}A$ for all $A\in\M_d.$
\end{itemize} The adjoint $\Phi^\dagger$ of a linear map $\Phi:\M_d\to\M_k$ is taken with respect to the Hilbert-Schmidt inner product. It is straightforward that $\Phi$ is PTP if and only if it's adjoint $\Phi^\dagger$ is positive and unital $(\Phi^\dagger(I_k)=I_d).$
For any linear map \(\mathcal{L}\colon \M_d\to \M_k,\) its diamond norm is defined by
  \[\normd{\mathcal{L}}=
 \max_{m\geq 1}\max_{\substack{X\in \M_d\otimes \M_m \\ X\neq 0}}
 \frac{\normone{(\mathcal{L}\otimes \mathcal{I}_m)(X)}}{\normone{X}}.
\] It is known that there exist unit vectors $|\psi\rangle,|\varphi\rangle\in \mathbb C^d\otimes\mathbb C^d$ such that $$\normd{\mathcal{L}}=
 \normone{(\mathcal{L}\otimes\mathcal{I}_d)(|\psi\rangle\langle\varphi|)}$$ and  $\|\mathcal{E}\|_\diamond =1$ for any quantum channel $\mathcal{E}$\cite[Chap.~3]{Watrous}.
For an isometry $V,$ let $\Ad_V(X)=VXV^*.$ The map $\tr_2:\M_k\otimes\M_r\to\M_k$ denotes the partial trace over the second system  $\tr_2(X\otimes B)=(\tr B)X.$

The following lemma is known, and we provide its proof for completeness.

\begin{lemma}[Trace-norm contraction]\label{lem:contraction}
If $\Lambda\colon \M_d\to \M_k$ is PTP, then
\begin{equation}
\norm{\Lambda(X)}_1\le\norm{X}_1 \qquad  \forall\ X\in\M_d.
\end{equation}
\end{lemma}
\begin{proof}
 Using the duality identity for trace norm:
\[\|Z\|_1=\max_{\|W\|_\infty\le 1}\big|\operatorname{tr}(W^\dagger Z)\big|,\]
we have
\[\|\Lambda(X)\|_1
=\max_{\|W\|_\infty\le 1}\big|\operatorname{tr}\big(W^\dagger\Lambda(X)\big)\big|.\]
Since \(\Lambda\) is trace-preserving, its adjoint \(\Lambda^\dagger\colon \M_k\to \M_d\) is unital: \(\Lambda^\dagger(I_k)=I_d.\)
Also, positivity of \(\Lambda\) is equivalent to positivity of \(\Lambda^\dagger.\) By Russo-Dye theorem (\cite{Ru}), we obtain the operator norm bound for \(\Lambda^\dagger:\)
\[\|\Lambda^\dagger(W^\dagger)\|_\infty \le \|W^\dagger\|_\infty \le 1,\quad \forall\ \|W\|_\infty\le 1.\]
Then
\[|\operatorname{tr}\big(W^\dagger\Lambda(X)\big)|
=|\operatorname{tr}\big(\Lambda^\dagger(W^\dagger)X\big)|\leq \|\Lambda^\dagger(W^\dagger)\|_\infty\|X\|_1,\]
and hence \[\|\Lambda(X)\|_1
=\max_{\|W\|_\infty\le 1}\big|\operatorname{tr}\big(W^\dagger\Lambda(X)\big)\big|\leq\|X\|_1,\]
\end{proof}

The following technical lemma will be needed.

\begin{lemma}\label{lem:projection}
Let $S\in\M_d^+$ with $I_d-S\geq 0$ and let $V\in\M_{d,k}$ be an isometry. If $V^\dagger SV=P$ is a projector $(P^\dagger=P=P^2),$ then $SV=VP.$ Consequently, $\ran V$ reduces $S.$
\end{lemma}
\begin{proof}
For $x\in\ker P,$ $$\ip{Vx}{SVx}=\ip{x}{V^\dagger SVx}=\ip{x}{Px}=0,$$ so $SVx=0.$ Furthermore, for $x\in\ran P,$ $$\ip{Vx}{(I-S)Vx}=\ip{Vx}{Vx}-\ip{x}{V^\dagger SVx}=0,$$ which implies  $SVx=Vx=VPx.$ Combining the two identities above yields $SV=VP.$ Thus $S(\ran V)\subseteq \ran V.$ Since $S=S^\dagger,$ $\ran V$ reduces $S.$
\end{proof}

A linear map $\Phi:\M_d\to\M_k$ is called a stochastic isometry if $\Phi$ is positive and $\|\Phi(H)\|_1=\|H\|_1$ for every $H\in\mathsf H_d.$ This definition is due to Busch\cite{Busch}. We will use the following finite-dimensional form of Busch's theorem \cite[Thms.~1 and~2]{Busch}.

\begin{lemma}\label{thm:busch}
A linear map $\mathcal{F}:\M_d\to\M_k$ is a stochastic isometry if and only if
\begin{equation}\label{eq:busch}
\mathcal{F}(X)=\sum_{j=1}^s p_jV_j\theta_j(X)V_j^\dagger,
\end{equation}
where $p_j>0$ with $\sum_{j=1}^s p_j=1$, $V_j\in\M_{k,d}$ satisfy $V_j^\dagger V_i=\delta_{ij}I_d,$ and each $\theta_j=\mathcal{I}_d$ or $\theta_j=\mathsf T$ on $\M_d.$ For $d\ge2,$ $\mathcal{F}$ is CP if and only if $\theta_j= \mathcal{I}_d$ for every $j=1,2,\cdots,s.$
\end{lemma}
The last assertion follows also by compressing $\mathcal{F}$ to each output block, as $\theta_j=\mathsf T$ cannot be CP. Formula~\eqref{eq:busch} preserves the trace norm of every complex matrix, because the blocks are orthogonal and all $\theta_j$ preserve singular values.

Fix a PTP map $\Phi:\M_d\to\M_k$ and define the intertwiner space $\mathcal{V}_+(\Phi)$ by
\begin{equation}\label{eq:intertwiners}
\cV_+(\Phi)=\{V\in \M_{d,k}:\ \Phi^\dagger(X)V=VX, \,\ \forall \ X\in\M_k\}.
\end{equation}
 Then $\cV_+(\Phi)$ depends on the given map $\Phi$ and has the following nice property.

\begin{lemma}\label{lem:scalargram} Let $\Phi:\M_d\to\M_k$ be a PTP map.
If $V,W\in\cV_+(\Phi)$, then $V^\dagger W$ is a scalar multiple of $I_k.$ The inner product
\begin{equation}\label{eq:intertwinerinner}
\ip{V}{W}_0=\frac1k\tr(V^\dagger W)
\end{equation}
therefore admits an orthonormal basis $V_1,\ldots,V_r$ satisfying $V_i^\dagger V_j=\delta_{ij}I_k.$ In particular, $r\le\lfloor \frac{d}{k}\rfloor.$
\end{lemma}
\begin{proof}
Hermiticity preservation gives $AV^\dagger=V^\dagger \Phi^\dagger(A)$ for every $A\in\M_k.$ Thus
\[
AV^\dagger W=V^\dagger \Phi^\dagger(A)W=V^\dagger WA.
\]
Since the commutate of $\M_k$ consists of scalars, it follows that $V^\dagger W$ is a scalar multiple of $I_k.$ Orthonormality in~\eqref{eq:intertwinerinner} gives the claimed matrix identities $V_i^\dagger V_j=\delta_{ij}I_k.$ Moreover, $r\le\lfloor \frac{d}{k}\rfloor$ follows from that the $r$ orthogonal ranges each have dimension $k.$
\end{proof}

\section{All CPTP Right Inverses}\label{sec:cpsections}

For a CPTP map \(\Phi,\) equivalent characterizations of the existence of a right CPTP inverse are established in~\cite{Li2026-1}. The following theorem, the main result of this section, extends this characterization from CPTP maps to PTP maps.

\begin{theorem}[CPTP right inverses]\label{thm:cpsections}
Let $\Phi:\M_d\to\M_k$ be PTP and let $r=\dim_\C\cV_+(\Phi).$ The following are equivalent:
\begin{enumerate}
\item There is a CPTP map $\mathcal{R}:\M_k\to\M_d$ with $\Phi\circ \mathcal{R}=\mathcal{I}_k;$
\item $r>0;$
\item There is an isometry $V:\C^k\to\C^d$ such that $\Phi(VXV^\dagger)=X$ for every $X\in\M_k;$
\item There exists a completely positive map $\mathcal{F}:\M_k\to\M_d$ with $\Phi\circ \mathcal{F}=\mathcal{I}_k.$ \end{enumerate}
If these conditions hold, then there are a $d-rk$ dimensional Hilbert space $\cH$ and a unitary operator
$U\in L((\C^k\otimes\C^r)\oplus\cH, \C^d)$
such that
\begin{equation}\label{eq:cpdecoder}
\Phi\!\left(U\begin{pmatrix}A&B\\ C&D\end{pmatrix}U^\dag\right)
=\tr_2(A)+\Theta(D),
\end{equation} for all $$\begin{pmatrix}A&B\\ C&D\end{pmatrix}\in L((\C^k\otimes\C^r)\oplus\cH),$$ where $A\in L(\C^k\otimes\C^r),$ $B\in L(\cH,\C^k\otimes\C^r),$ $C\in L(\C^k\otimes\C^r,\cH),$ $D\in L(\cH)$
and $\Theta:L(\cH)\to\M_k$ is PTP.  Moreover, the residual map $\Theta$ has no CPTP right inverse and every CPTP right inverse of $\Phi$ is uniquely of the form
\begin{equation}\label{eq:cpall}
\Psi_\sigma(X)=U((X\otimes\sigma)\oplus0)U^\dag,
\qquad \hbox{for } \ \ \ \sigma\in\cS_r.
\end{equation}

\end{theorem}

\begin{proof}
Suppose $\mathcal{R}(X)=\sum_j A_jXA_j^\dagger$ is a CPTP right inverse. Then $\sum_jA_j^\dagger A_j=I_k.$

$1) \Longrightarrow 2).$ If $\Phi\circ\mathcal{R}=\mathcal{I}_k,$ then
\begin{equation}\label{eq:kraussection}
 \mathcal{R}^\dagger(\Phi^\dagger(P))=\sum_jA_j^\dagger \Phi^\dagger(P)A_j=P
\end{equation}
for every projector $P\in\M_k.$ Since $0\le \Phi^\dagger(P)\le I_d,$ evaluating equation (11) on $\ker P$ shows that $$\Phi^\dagger(P)A_j(I_k-P)=0 \ \ \hbox{ for all } j.$$ Replacing $P$ by $I_k-P$ gives $$(I_d-\Phi^\dagger(P))A_jP=(\Phi^\dagger(I_k-P))A_jP=0.$$ Hence
\begin{equation}\label{eq:krausintertwine}
\Phi^\dagger(P)A_j=A_jP.
\end{equation}
It is well-known that all projectors $P$ span $\M_k,$ so $A_j\in\cV_+(\Phi)$ for all $j.$ By $\sum_jA_j^\dagger A_j=I_k,$  $A_j\neq0$ holds for at least one $j.$ Thus $r>0.$

$2) \Longrightarrow 3).$ If $0\ne V\in\cV_+(\Phi),$ Lemma~\ref{lem:scalargram} gives $V^\dag V=cI_k$ with $c>0$. After normalizing, $V$ is an isometry and $$V^\dagger \Phi^\dagger(X)V=X\  \ \hbox{ for every }\ X\in\M_k. $$ Taking adjoints gives $\Phi\circ\Ad_V=\mathcal{I}_k.$

$3) \Longrightarrow 4)$ is obvious. $4) \Longrightarrow 1).$ Since $\Phi$ is trace-preserving, it follows from $\Phi\circ \mathcal{F}=\mathcal{I}_k$ that
$$\mathrm{tr}(\mathcal{F}(X))=\mathrm{tr}(\Phi(\mathcal{F}(X)))=\mathrm{tr}(X)$$ for every $X\in\M_k.$ Hence $\mathcal{F}$ is a CPTP right inverse of $\Phi.$ This establishes the equivalence of the four assertions.

Choose an orthonormal basis $V_1,V_2,\ldots,V_r$ in Lemma~\ref{lem:scalargram}. For every $X\in \M_k,$  $\ran V_i$ reduces $\Phi^\dagger(X),$ since the intertwining relation holds also for $X^\dagger$ and $\Phi^\dagger(X^\dagger)=(\Phi^\dagger(X))^\dagger.$ Then $V_iV_i^\dagger\Phi^\dagger(X)=\Phi^\dagger(X)V_iV_i^\dagger$ for every $i,$ which implies that   $$(I_d-\sum_{i=1}^{r}V_iV_i^\dagger)\Phi^\dagger(X)=\Phi^\dagger(X)(I_d-\sum_{i=1}^{r}V_iV_i^\dagger).$$ Let $e_1,e_2,\ldots,e_r$ be an orthonormal basis of $\mathbb{C}^r$ and $$\mathcal{H}=\ran(I_d-\sum_{i=1}^{r}V_iV_i^\dagger)\subseteq \C^d.$$ Then $\cH$ is the reduced space of $\Phi^\dagger(X)$ with $\dim\cH=d-rk.$ Define an operator $U:(\C^k\otimes\C^r)\oplus\cH\longrightarrow\C^d$ by $$U(\sum_{i=1}^{r}x_i\otimes e_i+y)=\sum_{i=1}^{r}V_ix_i+y$$  for all $x_i\in \C^k$ and $y\in\cH_0.$ By a direct calculation,  $U$ is a unitary operator and
\begin{equation}\label{eq:Tdecomp}
\Phi^\dagger(X)=U[(X\otimes I_r)\oplus \mathcal{T}(X)]U^\dagger.
\end{equation}
Here $\mathcal{T}:\M_k\longrightarrow L(\cH)$ has the form $\mathcal{T}(X)=\Phi^\dagger(X)|_{\cH},$ which is positive and unital. So $\Theta=\mathcal{T}^\dagger$ is PTP. For any $Y\in\M_d,$ $U^\dagger YU\in L((\C^k\otimes\C^r)\oplus\cH)$ and we suppose $$U^\dagger YU=\begin{pmatrix}A&B\\ C&D\end{pmatrix},$$ where $A\in L(\C^k\otimes\C^r),$ $B\in L(\cH,\C^k\otimes\C^r),$ $C\in L(\C^k\otimes\C^r,\cH)$ and $D\in L(\cH).$ Then \begin{equation}\label{eq:dual}\begin{array}{rcl} \langle\Phi(Y), X\rangle &=&\langle Y, \Phi^\dagger(X)\rangle \\&=&\tr(Y^\dagger \Phi(X))\\&=&\tr\big\{Y^\dagger U((X\otimes I_r)\oplus \mathcal{T}(X))U^\dagger\big\}\\&=&\tr\big(\begin{pmatrix}A^\dagger&C^\dagger\\ B^\dagger&D^\dagger\end{pmatrix}\begin{pmatrix}X\otimes I_r&0\\ 0&\mathcal{T}(X) \end{pmatrix}\big)\\&=&\tr\big(A^\dagger(X\otimes I_r)+ D^\dagger\mathcal{T}(X)\big)\\&=&\tr(\tr_2(A^\dagger)X)+ \langle\mathcal{T}^\dagger(D), X\rangle \\&=& \langle\tr_2(A)+\Theta(D), X\rangle,\end{array}\end{equation} which implies $$\Phi\!\left(U\begin{pmatrix}A&B\\ C&D\end{pmatrix}U^\dag\right)=\Phi(Y)=\tr_2(A)+\Theta(D).$$

Note that a CPTP right inverse of $\Theta$ would provide a nonzero intertwiner with range in $\cH,$ by the first part of the proof. Extending it by zero would contradict the definition of $\cV_+(\Phi).$ Thus the residual map $\Theta$ has no CPTP right inverse.

By~\eqref{eq:krausintertwine}, the Kraus operators of $\mathcal{R}$ satisfies $A_j\in\cV_+(\Phi).$ Thus $A_j=\sum_{i=1}^r c_{ji}V_i,$ so
\begin{equation}\label{eq:sigmaKraus}
\mathcal{R}(X)=\sum_{i,j=1}^r\sigma_{ij}V_iXV_j^\dagger, \ \hbox{ where }
 \sigma_{ij}=\sum_l c_{li}\overline{c_{lj}}.
\end{equation}
Clearly, the $r\times r$ matrix $\sigma=(\sigma_{ij})$ is positive and $\tr\sigma=1$ follows from the equation $\sum_jA_j^\dagger A_j=I_k.$ Hence $\sigma\in\cS_r.$ For all $x_l\in \C^k$ and $y\in\cH_0,$  we have
\begin{equation}\label{eq:PsiKraus}\begin{array}{rcl}&&\mathcal{R}(X)(\sum\limits_{l=1}^{r}V_lx_l+y)\\&=&\sum\limits_{i,j=1}^r\sigma_{ij}V_iXV_j^\dagger(\sum\limits_{l=1}^{r}V_lx_l+y)
\\&=&\sum\limits_{i,j=1}^r\sigma_{ij}V_iXx_j\\&=&U(\sum\limits_{j=1}^{r}X x_j\otimes \sigma e_j)\\&=&U((X\otimes\sigma)\oplus0)U^\dag(\sum\limits_{l=1}^{r}V_lx_l+y). \end{array}\end{equation} So ~\eqref{eq:cpall} holds.  Conversely, every $\sigma\in\cS_r$ gives a CPTP right inverse by~\eqref{eq:cpdecoder}.
\end{proof}

\begin{corollary}[Geometry of CPTP right inverses]\label{cor:geometry} Let $\Phi:\M_d\to\M_k$ be PTP and let $r=\dim_\C\cV_+(\Phi)>0.$
Then the set of CPTP right inverses of \(\Phi\), denoted \(\Phi_{\text{rcp}}\), is affinely isomorphic to $\cS_r.$ Its real affine dimension is $r^2-1$. Its extreme points are the isometric right inverses, corresponding to rank-one $\sigma$. The CPTP right inverse of $\Phi$ is unique if and only if $r=1.$
\end{corollary}
\begin{proof}
Theorem~\ref{thm:cpsections} gives an affine bijection between $\Phi_{\text{rcp}}$ and $\cS_r.$ It is known that $\cS_r$ is a compact convex set whose minimal containing real affine subspace has dimension \(r^2-1.\) Thus the convex set $\Phi_{\text{rcp}}$ has real affine dimension  $r^2-1.$ Furthermore, the extreme points of $\cS_r$ are its rank-one projectors. If $\sigma=|u\rangle\langle u|$ with $u\in\C^r$ is a pure state, then $\Psi_\sigma=\Ad_{V_u}.$ Here $V_u\in\M_{d,k},$ defined by $V_ux=U[(x\otimes u)\oplus0],$ is an isometry and $U$ is as Theorem 1. So~\eqref{eq:cpall} implies that the extreme points of $\Phi_{\text{rcp}}$ are the isometric right inverses. In particular, the CPTP right inverse of \(\Phi\) is unique if and only if \(\Phi_{\text{rcp}}\) is a singleton, which by~\eqref{eq:cpall} is equivalent to \(r=1.\)
\end{proof}

 \vskip 0.2cm
It suffices to impose~\eqref{eq:intertwiners} on matrix units $E_{ij}=|i\rangle\langle j|.$ With column vectorization, stack the matrices
\begin{equation}\label{eq:linearalgorithm}
I_k\otimes \Phi^\dag(E_{ij})-E_{ij}^{\T}\otimes I_d,
\qquad 1\le i,j\le k.
\end{equation}
The nullspace of this stack is precisely the vectorized space $\cV_+(\Phi).$ Unvectorize the basis of the null space and perform orthonormalization using~\eqref{eq:intertwinerinner}. This gives the $V_i$ in Theorem~\ref{thm:cpsections}, and~\eqref{eq:sigmaKraus} gives all CPTP right inverses of $\Phi.$ There are $dk$ complex unknowns and $dk^3$ scalar equations before redundant constraints are removed.

There is also a general semidefinite feasibility formulation. For a linear map $\Psi:\M_k\to\M_d,$ define the Choi matrix of \(\Psi\) by
\begin{equation}
J(\Psi)=\sum_{i,j=1}^k E_{ij}\otimes\Psi(E_{ij})
\end{equation}  Let \(|\Omega_k\rangle=\sum_{i=1}^k |i\rangle\otimes |i\rangle\) be the unnormalized maximally entangled vector on \(\mathbb C^k\otimes\mathbb C^k.\)
By Choi's criterion \cite{Choi}, a CPTP right inverse of $\Phi$ exists if and only if
\begin{equation}\label{eq:sdp}
 J(\Psi)\ge0  \ \ \hbox{ and } \ \
(\mathcal{I}_k\otimes\Phi)(J(\Psi))=|\Omega_k\rangle\langle\Omega_k|.
\end{equation}
The trace-preserving property \(\operatorname{tr}_1 J(\Psi)=I_k\) is automatic: from \(\Phi\circ\Psi=\mathcal{I}_k\) and trace preservation of \(\Phi.\)
\section{Spectral-Gap Stability and Optimal Exponent}\label{sec:approx}
We first quantify the failure of the Kraus operators to satisfy the intertwining condition. The main theorem then uses the spectral gap to project these approximate intertwiners onto exact intertwiners.

\subsection{A Projection-Defect Inequality}
\begin{lemma}[Projection-defect estimate]\label{thm:approx}
Let $\Phi:\M_d\to\M_k$ be PTP and let $\Psi:\M_k\to\M_d$ be CPTP with Kraus operators $A_1,\ldots,A_s.$ For a projector $P\in\M_k,$ let
\begin{equation}\label{eq:app}
\eps_P=\norm{\Psi^\dagger\circ \Phi^\dagger (P)-P}_\infty.
\end{equation}
Then
\begin{equation}\label{eq:approxbound}
\sum_{j=1}^s (\Phi^\dagger(P)A_j-A_jP)^\dagger(\Phi^\dagger(P)A_j-A_jP)
\le\eps_P I_k.
\end{equation}
If
\begin{equation}
\norm{\Phi\circ\Psi-\mathcal{I}_k}_\diamond\le\eps,
\end{equation}
then $\eps_P\le\eps$ for every projector $P.$
\end{lemma}
\begin{proof}
Define $W:\C^k\to\C^d\otimes\C^s$ by $Wx=\sum_{j=1}^sA_jx\otimes e_j,$ where $e_1,e_2,\cdots, e_s$ is an orthornormal basis of $\C^s.$ Then $\sum_{j=1}^sA_j^\dagger A_j=I_k$ implies that $W^\dagger W=I_k.$ Let $$S=\Phi^\dagger(P)\otimes I_s  \ \hbox{ and }\ B=W^\dagger SW=\Psi^\dagger \circ\Phi^\dagger(P).$$ Clearly, $0\le S\le I_d\otimes I_s.$ Denoting by $D=SW-WP,$ we have $$\sum_{j=1}^s (\Phi^\dagger(P)A_j-A_jP)^\dagger(\Phi^\dagger(P)A_j-A_jP)=D^\dagger D$$ and
\begin{align}
D^\dagger D
&=W^\dagger S^2W-BP-PB+P\nonumber\\
&\le B-BP-PB+P\nonumber\\
&=(I_k-P)B(I_k-P)+P(I_k-B)P\nonumber\\&=(I_k-P)(B-P)(I_k-P)+P(P-B)P\nonumber\\
&\le\norm{B-P}_\infty I_k=\eps_P I_k.\label{eq:approxproof}
\end{align}
Thus~\eqref{eq:approxbound} holds.

 Let \(\Delta=\Phi\circ\Psi-\mathcal{I}_k:\M_k\to\M_k.\) Then
\(\|\Delta^\dagger\|_{\infty} \le \|\Delta\|_1 \le \|\Delta\|_\diamondsuit.\) Indeed, by definition of the adjoint map,
$$\begin{aligned}
\|\Delta^\dagger\|_{\infty}
&= \max_{\|A\|_\infty\le 1} \|\Delta^\dagger(A)\|_\infty \\
&= \max_{\|A\|_\infty\le 1}\;\max_{\|X\|_1\le 1} \big|\operatorname{tr}\big(X^\dagger \Delta^\dagger(A)\big)\big| \\
&= \max_{\|A\|_\infty\le 1}\;\max_{\|X\|_1\le 1} \big|\operatorname{tr}\big(\Delta(X)^\dagger A\big)\big| \\
&\le \max_{\|X\|_1\le 1} \|\Delta(X)^\dagger\|_1 \cdot \max_{\|A\|_\infty\le1}\|A\|_\infty \\
&= \max_{\|X\|_1\le1}\|\Delta(X)\|_1
= \|\Delta\|_1.
\end{aligned}$$ The diamond norm takes the supremum over all extensions \(\Delta\otimes\mathcal{I}_n,\) so
\[\|\Delta\|_\diamondsuit
= \sup_{n\ge 1} \big\|\Delta\otimes\mathcal{I}_n\big\|_1
\ge \big\|\Delta\otimes\mathcal{I}_1\big\|_1
= \|\Delta\|_1.\] Then $$\eps_P=\norm{\Psi^\dagger \circ\Phi^\dagger (P)-P}_\infty\leq\|\Delta^\dagger\|_{\infty}\leq\|\Delta\|_\diamondsuit\leq\eps.$$
\end{proof}

\subsection{The Constraint Operator and the Stability Theorem}
Fix $k\ge2$ and rank-one projections $P_1,\ldots,P_N$ spanning $\mathsf H_k$ over $\mathbb R.$ One may take $N=k^2$ and use the projections onto $e_l,$ $(e_l+e_j)/\sqrt2$, and $(e_l+\mathrm{i}e_j)/\sqrt2$ for $1\leq l<j\leq k.$ On the Hilbert space $\M_{d,k}$ with its Hilbert-Schmidt inner product, define $\mathcal{L}_l: \M_{d,k}\longrightarrow\M_{d,k}$ by \begin{equation}\label{eq:left}\mathcal{L}_j(X)=\Phi^\dagger(P_j)X-XP_j \ \ \hbox{ for } j=1,2,\cdots,N=n^2\end{equation}  and let
\begin{equation}\label{eq:gapoperator}
G_\Phi=\frac1N\sum_{j=1}^N \mathcal{L}_j^\dagger\mathcal{L}_j.
\end{equation}
Thus $G_\Phi\ge0$ and $$ \begin{array}{rcl}\ker G_\Phi&=&\bigcap_j \ker \mathcal{L}_j \\ &=& \{X:\  \Phi^\dagger(P_j)X=XP_j,\ \forall j=1,2,\cdots,N\}\\&=&\{X:\ \Phi^\dagger(P)X=XP,\ \forall P\in \mathsf H_k\}\\&=&\mathcal V_+(\Phi).\end{array}$$ So \(G_\Phi\neq 0,\) since no nontrivial projector $P$ satisfies \(\Phi^\dagger(P)X=XP\) for all \(X\in\M_{d,k}.\)  Let $\Pi$ be the projector onto $\ker G_\Phi$ and
\begin{equation}\label{eq:gap}
\lambda=\min\bigl\{\lambda(G_\Phi)\setminus\{0\}\bigr\}>0,
\end{equation} where \(\lambda(G_\Phi)\) denotes the set of all eigenvalues of \(G_\Phi.\)

For \(k\ge 2,\) we obtain the following approximate result concerning CPTP right inverses.

\begin{theorem}[Constructive stability of CPTP right inverses]\label{thm:stability}
Let $\Phi:\M_d\to\M_k$ be PTP  and let $G_\Phi,$ $\Pi$ and $\lambda$ be as above. Suppose $\Psi:\M_k\to\M_d$ is CPTP and
\begin{equation}\label{eq:smallerror}
\eps=\norm{\Phi\circ\Psi- \mathcal{I}_k}_\diamond<\lambda.
\end{equation}
Then there is a CPTP map $\Psi_0$ with $\Phi\circ\Psi_0= \mathcal{I}_k$ and
\begin{align}
\norm{\Psi-\Psi_0}_\diamond
&\le2\sqrt{2k\left(1-\sqrt{1-\frac{\eps}{ \lambda}}\right)}\nonumber\\
&\le2\sqrt{2k\frac{\eps}{ \lambda}}.
\label{eq:stabilitybound}
\end{align}
For Kraus representation $\Psi(X)=\sum_jA_jXA_j^\dagger$, put $B_j=\Pi A_j.$ There is a scalar $c\ge1-\frac{\eps}{ \lambda}>0$ such that $\sum_jB_j^\dagger B_j=cI_k,$ and a CPTP right inverse satisfying the bound is
\begin{equation}\label{eq:rounding}
\Psi_0(X)=\frac{1}{c}\sum_jB_jXB_j^\dagger.
\end{equation}
\end{theorem}
\begin{proof}
By Eq~\eqref{eq:left} and Lemma~\ref{thm:approx}, for  $i=1,2,\cdots,N$
\[
\sum_j \mathcal{L}_i(A_j)^\dagger\mathcal{L}_i(A_j)\le\eps I_k.
\]
Using ~\eqref{eq:gapoperator} and taking traces give
\begin{equation}\label{eq:gapenergy}
\sum_j\ip{A_j}{G_\Phi (A_j)}\le k\eps.
\end{equation}
Denote by $I$ the identity operator on the Hilbert space $\M_{d,k}.$  It follows from~\eqref{eq:gap} that $G_\Phi\ge\lambda(I-\Pi).$ Hence~\eqref{eq:gapenergy} implies that
\begin{equation}\label{eq:krausprojectiondistance}\begin{array}{rcl}
\delta^2:=\sum_j\norm{A_j-B_j}_2^2
&=&\sum_j\ip{A_j}{(I-\Pi) A_j}\\&\leq&\frac{1}{\lambda}\sum_j\ip{A_j}{G_\Phi (A_j)}\\&\le &\frac{k\eps}{\lambda}.
\end{array} \end{equation}
Each $$B_j=\Pi A_j\in\ker G_\Phi=\cV_+(\Phi),$$ so Lemma~\ref{lem:scalargram} gives $\sum_jB_j^*B_j=cI_k$ with $c\ge0$. Orthogonal projection and trace preservation of $\Psi$ yield
\begin{equation}\label{eq:roundingweight}
kc=\sum_j\norm{B_j}_2^2
=\sum_j\norm{A_j}_2^2-\delta^2=k-\delta^2.
\end{equation}
Thus $$1\ge c\ge1-\frac{\eps}{\lambda}>0.$$ Then Formula~\eqref{eq:rounding} is CPTP. Moreover, $B_j\in\cV_+(\Phi)$ yields
$\Phi^\dagger(X)B_j=B_jX$ for every $X\in \M_k,$ which yields
\[
\Psi_0^\dagger \circ\Phi^\dagger(X)=\frac{1}{c}\sum_jB_j^\dagger\Phi^\dagger(X) B_j =\frac{1}{c}\sum_jB_j^\dagger B_jX=X.
\]
This proves $\Phi\circ\Psi_0=\mathcal{I}_k.$

Let $W$ and \(W_0\) denote the Stinespring isometries obtained by stacking \(A_j\) and \(\frac{B_j}{\sqrt{c}}\) in a common environment. The Hilbert-Schmidt projection identity \[\sum_j\operatorname{tr}(A_j^\dagger B_j)=\sum_j\operatorname{tr}(A_j^\dagger \Pi A_j)=\sum_j\operatorname{tr}(B_j^\dagger B_j)=kc\] gives
\begin{equation}\label{eq:stinespringprojection}
\begin{aligned}
&\|W-W_0\|_2^2
\\=&\|W\|_2^2+\|W_0\|_2^2 - 2\operatorname{Re}\langle W,W_0\rangle \\
=&\sum_j\|A_j\|_2^2 + \sum_j\left\|\frac{B_j}{\sqrt{c}}\right\|_2^2 -2\operatorname{Re}\sum_j\operatorname{tr}(\frac{A_j^*B_j}{\sqrt{c}}) \\
=&k +k-2\frac{kc}{\sqrt{c}}\\=&2k(1-\sqrt{c})\leq2k\left(1-\sqrt{1-\frac{\eps}{ \lambda}}\right).
\end{aligned}
\end{equation}
Using the Stinespring continuity \cite{KSW}, we have
\begin{equation}\label{eq:stinespringdistance}
\norm{\Psi-\Psi_0}_\diamond
\le2\norm{W-W_0}_\infty
\le2\norm{W-W_0}_2.
\end{equation}
  Combining~\eqref{eq:roundingweight}-\eqref{eq:stinespringdistance} shows the first bound. The second follows from $1-\sqrt{1-t}\le t$ for $0\le t\le1$.
\end{proof}

\begin{remark} More generally, in Theorem~\ref{thm:stability}, the error \(\varepsilon\) may be replaced throughout by
\begin{equation}\label{eq:observableerror}
\eta=\frac1N\sum_{j=1}^N\norm{\Psi^\dagger\circ \Phi^\dagger(P_j)-P_j}_\infty,
\end{equation}
whenever \(\eta<\lambda.\) Indeed, ~\eqref{eq:approxbound} in Lemma~\ref{thm:approx} implies \[\sum_j L_i(A_j)^\dagger L_i(A_j)\le \big\|\Psi^\dagger\circ\Phi^\dagger(P_i)-P_i\big\|_\infty\, I_k\] for $i=1,2,\cdots,N.$ Then \[\begin{aligned}
\sum_j\langle A_j,G_\Phi (A_j)\rangle
&=\sum_j\big\langle A_j,\big(\frac1N\sum_{i=1}^N L_i^\dag L_i\big)A_j\big\rangle \\
&=\frac1N\sum_{i=1}^N \sum_j \langle A_j, L_i^\dag L_i(A_j)\rangle \\
&=\frac1N\sum_{i=1}^N \sum_j\langle L_i (A_j),  L_i(A_j)\rangle \\
&=\frac1N\sum_{i=1}^N \operatorname{tr}\big(\sum_j L_i(A_j)^\dagger L_i(A_j)\big)\\&\leq k\eta.
\end{aligned}\] Replacing \(\varepsilon\) with \(\eta\), the rest of the proof carries over unchanged.
Since \(\|\Lambda\|_\infty \le \|\Lambda^\dagger\|_{1}\leq\|\Lambda^\dagger\|_\diamond\) for any linear map \(\Lambda\) between matrix spaces, applying this with \(\Lambda = (\Phi\circ\Psi- \mathcal{I}_k)^\dagger\) gives
\[\big\|(\Phi\circ\Psi- \mathcal{I}_k)^\dagger(P_j)\big\|_\infty\le\|\Phi\circ\Psi- \mathcal{I}_k\|_\diamond\] for each rank-one projector \(P_j,\) and averaging yields
\[\frac1N\sum_{j=1}^N\big\|\Psi^\dagger \circ\Phi^\dagger(P_j)-P_j\big\|_\infty\leq\|\Phi\circ\Psi-\mathcal{I}_k\|_\diamond.\] That is, \(\eta\le\varepsilon.\)  \end{remark}

\begin{corollary} \label{cor:gapcertificate}
If $\cV_+(\Phi)=\{0\} $ and \(\lambda_{\min}(G_\Phi)\) is the smallest eigenvalue of \(G_\Phi,\)  then
\begin{equation}\label{eq:errorfloor}
\begin{array}{rl}&\inf\{\norm{\Phi\circ\Psi-\mathcal{I}_k}_\diamond:\ \Psi\hbox{ is } \mathrm{CPTP} \hbox{ from } \M_k \hbox{ into }\M_d \}
\\\ge&\lambda_{\min}(G_\Phi)>0.\end{array}
\end{equation}
\end{corollary}
\begin{proof} Since $\cV_+(\Phi)=\{0\},$ it follows that $G_\Phi$ is positive invertible, so \(\lambda_{\min}(G_\Phi)>0\) and \(G_\Phi\geq\lambda_{\min}(G_\Phi)I.\) By Theorem 1, we conclude that $\Phi$ admits no CPTP right inverse. Let $\Psi:\M_k\to\M_d$ be a CPTP map.
If $$\norm{\Phi\circ\Psi-\mathcal{I}_k}_\diamond<\lambda_{\min}(G_\Phi),$$ then Theorem 2 implies that $\Phi\circ\Psi=\mathcal{I}_k.$ This is a contradiction. Thus~\eqref{eq:errorfloor} holds.
\end{proof}

The theorem bounds the distance to the family of exact inverses for the fixed map. Its constant depends on the logical dimension and the chosen constraint gap. It provides no uniform guarantee as this gap tends to zero. In particular, small perturbations of the decoder need not preserve the property of being an exact inverse. The following Example~\ref{ex:depolarization} illustrates this distinction.

\section{All PTP Right Inverses}\label{sec:positivesections}
Suppose $k\ge2 $ and $\Phi:\M_d\to\M_k$ is a PTP map. For the characterization of all PTP right inverses of \(\Phi\), we define
\begin{equation}\label{eq:minusintertwiner}
\cV_-(\Phi)=\{V\in M_{d,k}:\Phi^\dagger(X)V=VX^\top,\ \forall X\in\M_k\},
\end{equation}
a space essentially related to \(\cV_+(\Phi).\)
As in Lemma~\ref{lem:scalargram}, this is a Hilbert space with the inner product~\eqref{eq:intertwinerinner}. Let $$r_\pm=\dim_\C\cV_\pm(\Phi).$$

\begin{lemma}\label{lem:opposites}
If $V\in\cV_+(\Phi)$ and $W\in\cV_-(\Phi)$, then $V^\dagger W=0.$
\end{lemma}
\begin{proof}
Set $C=V^\dagger W.$ Then $$XC=XV^\dagger W=V^\dagger\Phi^\dagger(X)W=V^\dagger WX^\T=CX^\T$$ for every $X\in\M_k.$ Taking diagonals $X$ shows that $C={\rm diag}(c_1,c_2,\cdots,c_k)$ is diagonal. For $i\ne j,$ taking $X=E_{ij}=|i\rangle\langle j|$ gives $c_jE_{ij}=c_jE_{ji}$, so $c_j=0.$ Since $k\ge2,$ every diagonal entry $c_i=0,$ so $V^\dagger W =C=0.$
\end{proof}

\begin{theorem}[PTP right inverses]\label{thm:ptpsections}
A PTP map $\Phi:\M_d\to\M_k$ has a PTP right inverse if and only if $r_++r_->0.$ There is a unitary identification
\begin{equation}\label{eq:bothdecomp}
\C^d\simeq(\C^k\otimes\C^{r_+})
\oplus(\C^k\otimes\C^{r_-})\oplus\cH_0
\end{equation}
such that, writing $Y=U(Y_{ab})_{a,b\in\{+,-,0\}}U^\dag$,
\begin{equation}\label{eq:bothdecoder}
\Phi(Y)=\Tr_{r_+}(Y_{++})+
(\Tr_{r_-}(Y_{--}))^\T+\Theta(Y_{00}),
\end{equation}
where $\Theta$ is PTP and has no PTP right inverse, and $(Y_{ab})_{a,b\in\{+,-,0\}}\in L((\C^k\otimes\C^{r_+})
\oplus(\C^k\otimes\C^{r_-})\oplus\cH_0).$ All PTP right inverses of $\Phi$ are determined by
\begin{equation}\label{eq:allptpsections}
\Psi(X)=U((X\otimes\sigma_+)\oplus
(X^\T\otimes\sigma_-)\oplus0)U^\dag,
\end{equation}
where
\begin{equation}\label{eq:weightsboth}
\sigma_\pm\ge0 \qquad \hbox{and }\  \ \ \   \tr\sigma_++\tr\sigma_-=1.
\end{equation}
Such a PTP right inverse is CP if and only if $\sigma_-=0.$
\end{theorem}

\begin{proof}
Suppose $\Phi\circ\Psi=\mathcal{I}_k$ and $\Psi$ is PTP. Lemma~\ref{lem:contraction} gives
\begin{equation}
\norm{X}_1=\norm{\Phi\circ\Psi(X)}_1\le\norm{\Psi(X)}_1\le\norm{X}_1
\end{equation}  for every  $X\in \M_k.$
By Theorem~\ref{thm:busch},
\begin{equation}\label{eq:sectionbranches}
\Psi(X)=\sum_{j=1}^n p_jF_j\theta_j(X)F_j^\dagger,
\end{equation}
with orthogonal isometries $F_j$ and $\theta_j\in\{ \mathcal{I}_k,\T\}.$ For a rank-one projector $P,$
\begin{equation}
P=\Phi\circ\Psi(P)=\sum_{j=1}^n p_j\Phi(F_j\theta_j(P)F_j^\dagger).
\end{equation}
Every term on the right is a state. Extremality of $P$ implies that each term $\Phi(F_j\theta_j(P)F_j^\dagger)=P.$ Since rank-one projectors span the algebra $\M_k$ and $\theta_j^2=\mathcal{I}_k,$ it follows that
\begin{equation}\label{eq:branchrecovery}
\Phi(F_jXF_j^\dagger)=\theta_j(X), \qquad \forall\ X\in\M_k.
\end{equation}
Consequently $F_j^\dagger \Phi^\dagger(P)F_j=\theta_j(P)$ for every projector $P.$ Then Lemma~\ref{lem:projection} yields
$\Phi^\dagger(P)F_j=F_j\theta_j(P).$ By linear extension, we have $\Phi^\dagger(X)F_j=F_j\theta_j(X)$ for all $X\in\M_k,$ so $F_j\in\cV_+(\Phi)$ or $F_j\in\cV_-(\Phi).$

Choose orthonormal bases $\{W_1,W_2,\cdots,W_{r_+}\}$ and $\{V_1,V_2,\cdots,V_{r_-}\}$ of spaces $\cV_+(\Phi)$ and $\cV_-(\Phi),$ respectively. Then $W_i$ and $V_j$ are isometries. By Lemma~\ref{lem:opposites}, $\cV_+(\Phi)$ and $\cV_-(\Phi)$ are mutually orthogonal. Thus $$P_0:=I_d-\sum_{i=1}^{r_+}W_iW_i^\dagger-\sum_{j=1}^{r_-}V_jV_j^\dagger$$ is a projector. Denote by $ \mathcal{H}_0=\ran P_0.$ Clearly, \(\operatorname{ran}(W_i)\) and \(\operatorname{ran}(V_j)\) reduce each \(\Phi^\dagger(X)\), so \(\mathcal{H}_0\) reduces every \(\Phi^\dagger(X)\). Let $e_1,e_2,\ldots,e_{r_+}$ be an orthonormal basis of $\mathbb{C}^{r_+}$ and $f_1,f_2,\ldots,f_{r_-}$ be an orthonormal basis of $\mathbb{C}^{r_-}.$ Define an operator $U:(\C^k\otimes\C^{r_+})\oplus(\C^k\otimes\C^{r_-})\oplus\cH_0\longrightarrow\C^d$ by $$U(\sum_{i=1}^{r_+}x_i\otimes e_i+\sum_{j=1}^{r_-}y_j\otimes f_j+y)=\sum_{i=1}^{r_+}W_ix_i+\sum_{j=1}^{r_-}V_jy_j+y$$  for all $x_i,y_j\in \C^k$ and $y\in\cH_0.$ By a direct calculation,  $U$ is a unitary operator and
\begin{equation}
\Phi^\dagger(X)=U((X\otimes I_{r_+})\oplus
(X^\T\otimes I_{r_-})\oplus \mathcal{T}_0(X))U^\dagger,
\end{equation} where $\mathcal{T}_0:\M_k\longrightarrow L(\cH_0)$ has the form $\mathcal{T}_0(X)=\Phi^\dagger(X)|_{\cH_0},$ which is positive and unital. Setting \(\Theta=\mathcal{T}_0^\dagger\), a proof analogous to that for~\eqref{eq:dual} yields~\eqref{eq:bothdecoder}.

A positive right inverse of $\Theta$ would produce $\cV_+(\Theta)\neq\{0\}$ or $\cV_-(\Theta)\neq\{0\}$ supported on $\cH_0,$ by the preceding argument. Extending it by zero on ${\cH_0}^\bot$ would contradict the definition of $\cV_+(\Phi)$ or $\cV_-(\Phi).$ Thus the residual map $\Theta$ has no PTP right inverse.

If $\Psi$ is a PTP right inverse of $\Phi,$ then $\Psi$ has the form~\eqref{eq:sectionbranches}. By the above proof, $F_j\in\cV_+(\Phi)$ or $F_j\in\cV_-(\Phi).$ Without loss of generality, we assume that $F_i\in\cV_+(\Phi)$ for $i=1,2,\cdots,m$ and $F_j\in\cV_-(\Phi)$ for $j=m+1,\cdots,n.$ Thus $F_i=\sum_{l=1}^{r_+} \lambda_{il}W_l$ for $i\leq m$ and $F_j=\sum_{i=1}^{r_-}\mu_{ji}V_i$ for $j\geq m+1.$  So
\begin{equation}\label{eq: 12}
\Psi(X)=\sum_{i,j=1}^{r_+}\sigma_{+ij}W_iXW_j^\dagger+\sum_{i,j=1}^{r_-}\sigma_{-ij}V_iXV_j^\dagger, \end{equation}
where $$\sigma_{+ij}=\sum_{l=1}^m \lambda_{li}\overline{\lambda_{lj}} \ \hbox{ and } \ \sigma_{-ij}=\sum_{l=m+1}^n \mu_{li}\overline{\mu_{lj}}.$$
Clearly, the $r_+\times r_+$ matrix $\sigma_+=(\sigma_{+ij})$ and the $r_-\times r_-$ matrix $\sigma_-=(\sigma_{-ij})$ are positive and $\tr\sigma_++\tr\sigma_-=1.$ Using a similar calculation to~\eqref{eq:PsiKraus}, we obtain~\eqref{eq:allptpsections}.  Conversely,~\eqref{eq:allptpsections} and~\eqref{eq:bothdecoder} immediately yield $\Phi\circ\Psi=\mathcal{I}_k.$

If $\sigma_-\ne0,$ choose an eigenvector with positive eigenvalue. Compression of~\eqref{eq:allptpsections} onto the corresponding $k$-dimensional subspace is a positive multiple of transposition. It is not CP for $k\ge2,$ so neither is $\Psi.$ If $\sigma_-=0$, it is obvious that the map $\Psi$ is CP.
\end{proof}

Thus the set of positive right inverses is affinely the state space of $\M_{r_+}\oplus\M_{r_-}$. Its affine dimension is $r_+^2+r_-^2-1$, and its extreme points are single identity or transpose maps.

\begin{corollary}[Channel decoders]\label{cor:cpdecoder}
If $\Phi$ is a quantum channel, then $r_-=0.$ Hence every PTP right inverse of a quantum channel is CPTP, and all such right inverses are given by~\eqref{eq:cpall}.
\end{corollary}
\begin{proof}
If $\cV_-(\Phi)$ contained a nonzero element, normalization would give an isometry $V.$ By~\eqref{eq:minusintertwiner}, we have $$V^\dag\Phi^\dag(X)V=V^\dagger VX^\T=X^\T,\qquad \forall\ X\in\M_k.$$ For $k\ge2,$ the left side $X\longmapsto V^\dag\Phi^\dag(X)V$ is CP, whereas the transposition map $\T$ on $\M_k$ is not. When $k=1,$ if $\Phi$ is PTP, then $\Phi$ is CPTP and every PTP right inverse is $z\mapsto z\rho$ for a density matrix $\rho\in\M_d,$ so every PTP right inverse is CPTP.
\end{proof}

\section{PTP and CPTP Left Inverses}\label{sec:left}
We now return to characterize all PTP left inverses of $\Phi:\M_d\to\M_k$ with $d\geq2.$
Our results show that if a PTP map $\Phi:\M_d\to\M_k$ admits a CPTP left inverse, then \(\Phi\) itself is CPTP.

\begin{theorem}[Existence of PTP left inverses]\label{thm:leftexistence}
For a PTP map $\Phi:\M_d\to\M_k,$ the following are equivalent:
\begin{enumerate}
\item $\Phi$ has a PTP left inverse;
\item $\norm{\Phi(X)}_1=\norm{X}_1$ for every $X\in\M_d;$
\item $\norm{\Phi(H)}_1=\norm{H}_1$ for every $H=H^\dagger;$
\item $\Phi$ has the representation~\eqref{eq:busch}.
\end{enumerate}
\end{theorem}
\begin{proof}
Let $\Psi$ be a PTP left inverse of $\Phi.$ The implication $1)\Rightarrow2)$ follows by applying Lemma~\ref{lem:contraction} to both maps.
That is, $$\norm{X}_1=\norm{\Psi(\Phi(X))}_1\leq\norm{\Phi(X)}_1\leq\norm{X}_1$$ for every $X\in\M_d.$ $2)\Rightarrow3)$ is immediate. The equivalence $3)\Leftrightarrow4)$ is Lemma~\ref{thm:busch}. Finally, $4)\Rightarrow1)$ follows from Theorem~\ref{thm:allleft} below.
\end{proof}

\begin{theorem}[All PTP left inverses]\label{thm:allleft}
Let $\Phi:\M_d\to\M_k$ be a PTP map with the form
\begin{equation}\label{eq:leftencoding}
\Phi(X)=\sum_{i=1}^s p_iV_i\theta_i(X)V_i^\dag,
\end{equation}
where $P_i,$ $V_i$ and $\theta_i$ are as in Lemma~\ref{thm:busch}. Suppose
\begin{equation}
P=\sum_{i=1}^sV_iV_i^\dag \ \ \hbox{ and }\ \  Q=I_k-P.
\end{equation}
Then all PTP left inverses of $\Phi$ are exactly the maps of the form
\begin{equation}\label{eq:allleft}
\Psi(Y)=\sum\limits_{i=1}^s\theta_i(V_i^\dag YV_i)+\Theta(QYQ),
\end{equation}
where $\Theta:Q\M_kQ\to\M_d$ is an arbitrary PTP map. For $d\ge2,$ such a left inverse is CP precisely when all $\theta_i=\mathcal{I}_d$ and $\Theta$ is CP.
\end{theorem}

\begin{proof}
Obviously, every map $\Psi$ in~\eqref{eq:allleft} is positive and  $$\begin{array}{rcl}\tr(\Psi(Y))&=&\sum\limits_{i=1}^s\tr(\theta_i(V_i^\dag YV_i))+\tr(\Theta(QYQ))\\&=&\sum\limits_{i=1}^s\tr(V_iV_i^\dag Y)+\tr(QY)=\tr Y\end{array} $$  so $\Psi$ is PTP. Orthogonality $V_j^\dagger V_i=\delta_{ij}I_d$  gives $QV_i=0,$ and hence
\begin{equation}
\Psi\circ\Phi(X)=\sum\limits_{i=1}^s p_i\theta_i^2(X)=X.
\end{equation}
Conversely, suppose $\Psi$ is a PTP left inverse. For each rank-one projector $E\in\M_d,$
\begin{equation}
E=\Psi\circ\Phi(E)=\sum\limits_{i=1}^s p_i\Psi(V_i\theta_i(E)V_i^\dagger).
\end{equation}
Extremality of $E$ yields $\Psi(V_iZV_i^\dagger)=\theta_i(Z)$ for every $Z\in\M_d.$ Then $\Psi^\dagger$ is positive and unital with
\begin{equation}
V_i^\dagger \Psi^\dagger(E)V_i=\theta_i(E).
\end{equation}
Lemma~\ref{lem:projection} shows that each $\ran V_i$ reduces $\Psi^\dagger(E).$ Since all rank-one projectors span $\M_d,$ $\ran V_i$ reduces  $\Psi^\dagger(X)$ for every $i$ and $X\in\M_d.$ Thus $$\begin{array}{rcl}\Psi^\dagger(X)&=&\sum\limits_{i=1}^sV_iV_i^\dagger\Psi^\dagger(X) V_iV_i^\dagger+Q\Psi^\dagger(X)Q\\&=&\sum\limits_{i=1}^sV_i \theta_i(X)V_i^\dagger+Q\Psi^\dagger(X)Q, \end{array}$$ which  yields $$\Psi(Y)=\sum\limits_{i=1}^s\theta_i(V_i^\dag YV_i)+\Psi(QYQ)$$ for all $Y\in\M_k.$ Define $\Theta:Q\M_kQ\to\M_d$ by $\Theta=\Psi\circ \mathcal{Q}|_{Q\M_kQ},$ where $\mathcal{Q}(Y)=QYQ$ is a completely contractive map on $\M_k.$  Then $\Theta$ is a PTP map and~\eqref{eq:allleft} holds.

If $\Psi$ is CP, then each compression $Z\mapsto\Psi(V_iZV_i^\dagger)=\theta_i(Z)$ is CP and so is $\Theta=\Psi\circ \mathcal{Q}|_{Q\M_kQ}.$ Thus all $\theta_i$ are identity maps when $d\ge2.$ The other direction is straightforward.
\end{proof}

\begin{corollary}[Existence of CPTP left inverses]\label{cor:positiveCPleft}
Let $\Phi:\M_d\to\M_k$ be a PTP map. Then $\Phi$ has a CPTP left inverse if and only if $\Phi$ is itself CPTP and $\Phi$ has a PTP left inverse.
\end{corollary}
\begin{proof}
Necessity follows because Theorem~\ref{thm:allleft} excludes every transpose branch. Sufficiency, if $\Phi$ is a quantum channel and $\Psi$ is a PTP left inverse of $\Phi,$ then Theorem~\ref{thm:leftexistence} implies that \(\Phi\) is a trace-norm isometry. By virtue of~\cite{Li2025-1},  $\Phi$ has a CPTP left inverse.
\end{proof}

The existence statement of CPTP left inverses  does not mean that every PTP left inverse is CP. For a quantum channel \(\Phi\), all CPTP left inverses of \(\Phi\) are characterized in~\cite{Li2026}. If $Q\ne0,$ the residual map in~\eqref{eq:allleft} may be positive but not CP. The following Example~\ref{ex:leftnoncp} makes this distinction explicit.

\section{HPTP left and right Inverses}\label{sec:linear}
In this section we characterize the HPTP left and right inverses of \(\Phi\). Here \(\Phi\) need only be HPTP, so the positivity assumption can be dropped.

\begin{proposition}[HPTP right inverses]\label{prop:hptright}
An HPTP map $\Phi:\M_d\to\M_k$ has an HPTP right inverse if and only if $\Phi$ is surjective. In this case,
\begin{equation}\label{eq:canonicalright}
\Gamma=\Phi^\dagger\circ(\Phi\circ\Phi^\dagger)^{-1}
\end{equation}
is HPTP. All complex linear right inverses of $\Phi$ are
\begin{equation}\label{eq:affineright}
\Gamma+\Upsilon, \hbox{ where } \Upsilon:\M_k\to\M_d \hbox{ are linear maps with } \Phi\circ\Upsilon=0.
\end{equation}
The sum \(\Gamma+\Upsilon\) of~\eqref{eq:affineright} is trace-preserving. And \(\Gamma+\Upsilon\) is HP if and only if \(\Upsilon\) is HP.
\end{proposition}
\begin{proof}
Obviously, if $\Phi$ is a right inverse, then $\Phi$ is surjective. Conversely, surjectivity of $\Phi$ implies that $\Phi\circ\Phi^\dagger$ is an bijective, so the inverse map $(\Phi\circ\Phi^\dagger)^{-1}$ is well defined  and  $$\Phi\circ \Gamma=\Phi\circ[\Phi^\dagger\circ(\Phi\circ\Phi^\dagger)^{-1}]
=(\Phi\circ\Phi^\dagger)\circ(\Phi\circ\Phi^\dagger)^{-1}=\mathcal{I}_k.$$ It is clear that the adjoint $\Phi^\dagger$ is HP. The inverse of an invertible HP map is HP because it commutes with taking adjoints. Hence $\Gamma$ is HP. Trace preservation follows from $$\tr \Gamma(X)=\tr\Phi (\Gamma(X))=\tr X.$$ Then~\eqref{eq:affineright} is clear. Finally, $$\tr\Upsilon(X)=\tr\Phi(\Upsilon(X))=0.$$ Thus $$\tr [(\Gamma+\Upsilon)(X)]=\tr(\Gamma(X))=\tr X.$$
\end{proof}

\begin{remark} For an explicit description of all HPTP right inverses of $\Phi,$ let $A_1,\ldots,A_m$ be an orthonormal basis of the real Hilbert space $\ker\Phi\cap{\mathsf H_d},$ where $m=d^2-k^2.$ Since $\Phi$ preserves trace, it follows that $A_i$ are traceless. By Resize representation theorem, $\Upsilon:\M_k\to\M_d$ is an Hermitian preserving with $\Phi\circ\Upsilon=0$ if and only if there exist Hermitian matrices $B_1,B_2,\cdots,B_m\in\M_k$ such that $\Upsilon(X)=\sum_{i=1}^m\tr(B_iX)A_i.$  Thus  all HPTP right inverses of $\Phi$ are
\begin{equation}
X\longmapsto\Gamma(X)+\sum_{i=1}^m\tr(B_iX)A_i,
\  \ \hbox{ where } B_i=B_i^\dagger\in\M_k.
\end{equation} \end{remark}

\begin{proposition}[HPTP left inverses]\label{prop:hptleft}
An HPTP map $\Phi:\M_d\to\M_k$ has an HPTP left inverse if and only if $\Phi$ is injective. For an injective $\Phi,$ set
\begin{equation}
\mathcal{L}=(\Phi^\dagger\circ\Phi)^{-1}\circ\Phi^\dagger.
\end{equation}
For any $\rho\in\cS_d,$ the map
\begin{equation}\label{eq:correctedleft}
\mathcal{L}_\rho(Y)=\mathcal{L}(Y)+[\tr Y-\tr \mathcal{L}(Y)]\rho
\end{equation}
is an HPTP left inverse of $\Phi.$ All HPTP left inverses of $\Phi$ are $\mathcal{L}_\rho+\Omega,$ where $\Omega:\M_k\to\M_d$ is HP with $\Omega\circ\Phi=0$ and $\tr \Omega(Y)=0$ for every $Y\in\M_k.$
\end{proposition}
\begin{proof}
The necessity of injectivity is immediate. If $\Phi$ is injective, then $\Phi^\dagger\circ\Phi$ is bijective and  $$\mathcal{L}\circ\Phi=(\Phi^\dagger\circ\Phi)^{-1}\circ\Phi^\dagger\circ\Phi=\mathcal{I}_d.$$
Since $\Phi$ is HP, it follows that $\Phi^\dagger\circ\Phi$ is HP. A direct proof implies that $(\Phi^\dagger\circ\Phi)^{-1}$ is HP, so $\mathcal{L}$ is HP. It is clear that
$\mathcal{L}_\rho\circ\Phi(X)=X$ and $\mathcal{L}_\rho$ is HPTP. The last statement is obvious.
\end{proof}

\begin{remark}  For an explicit parametrization of  all HPTP left inverses of $\Phi,$ choose an orthonormal basis $F_1,\ldots,F_m$ of the real Hilbert space
$\ker\Phi^\dagger\cap{\mathsf H_k},$
 where $m=k^2-d^2.$
Then  $\Psi$ is an HPTP left inverse of $\Phi$ if and only if there exist Hermitian matrices $A_i\in\M_d$ with $\operatorname{tr}A_i=0$ such that
\[\Psi(Y)=\mathcal{L}_\rho(Y)
+\sum_{i=1}^{m}\operatorname{tr}(F_iY)\,A_i,
 \]
Observe that the Hilbert-Schmidt left inverse \(\mathcal{L}\) need not be TP. The trace correction in~\eqref{eq:correctedleft} is necessary. By contrast, every right inverse of a TP map is automatically TP. \end{remark}

\section{Diamond Norm and Optimal Signed Simulation}\label{sec:operational}
The parametrization in Theorem~\ref{thm:ptpsections} makes operational distances explicit. In this section $k\ge2,$ and both inverse families use the same fixed unitary identification $U.$ Write $\boldsymbol\sigma=(\sigma_+,\sigma_-)$ and denote the right inverse in~\eqref{eq:allptpsections} by $\Psi_{\boldsymbol\sigma}$.

\subsection{Exact Distance Formulas}
\begin{corollary}[Diamond-norm distance]\label{thm:diamondgeometry}
For any two positive right inverses of the PTP map $\Phi,$
\begin{equation}\label{eq:diamondgeometry}
\norm{\Psi_{\boldsymbol\sigma}-\Psi_{\boldsymbol\tau}}_\diamond
=\norm{\sigma_+-\tau_+}_1
 +k\norm{\sigma_--\tau_-}_1.
\end{equation}
In particular, on the CPTP family $\sigma\mapsto\Psi_\sigma$ is an isometry from trace distance to diamond distance. If $p=\tr\sigma_-$, then
\begin{equation}\label{eq:inversenorm}
\norm{\Psi_{\boldsymbol\sigma}}_\diamond=1+(k-1)p.
\end{equation}
If $r_+>0$, the distance to the CPTP right inverses of $\Phi$ is
\begin{equation}\label{eq:distancephysical}
\inf_{\substack{\Lambda: \ \mathrm{CPTP}\\ \Phi\circ\Lambda=\mathcal{I}_k}}
\norm{\Psi_{\boldsymbol\sigma}-\Lambda}_\diamond=(k+1)p.
\end{equation}
\end{corollary}
\begin{proof}
 It is known that the diamond norm of the transpose map $\mathsf T $ on \(\M_k \) satisfies
\(\|\mathsf T\|_\diamond = k\) (\cite{RegulaTakagiGu,Watrous}).
Let $D_\pm=\sigma_\pm-\tau_\pm.$ For every $Q\in\M_k\otimes\M_k,$  orthogonality of the output blocks gives
\begin{align*}
&\norm{((\Psi_{\boldsymbol\sigma}-\Psi_{\boldsymbol\tau})\otimes\mathcal{I}_k)(Q)}_1\\
=&\norm{Q}_1\norm{D_+}_1
+\norm{(\T\otimes\mathcal{I}_k)(Q)}_1\norm{D_-}_1\\
\le&\norm{Q}_1(\norm{D_+}_1+k\norm{D_-}_1).
\end{align*}
Here unitary conjugations and tensor-factor permutations do not affect the trace norms. Thus $$\norm{\Psi_{\boldsymbol\sigma}-\Psi_{\boldsymbol\tau}}_\diamond
\leq\norm{\sigma_+-\tau_+}_1
 +k\norm{\sigma_--\tau_-}_1.$$  Equality is attained simultaneously in both terms by the normalized maximally entangled input $$\frac{1}{k}|\Omega_k\rangle\langle \Omega_k|=\frac{1}{k}\sum_{i,j=1}^k |i\rangle\langle j|\otimes |i\rangle\langle j|.$$ This yields~\eqref{eq:diamondgeometry}. The same argument with $D_\pm=\sigma_\pm$ proves~\eqref{eq:inversenorm}.

Every CPTP right inverse $\Lambda$ of $\Phi$ has parameters $(\tau_+,0)$ with $\tr\tau_+=1.$ By ~\eqref{eq:diamondgeometry}, $$\norm{\Psi_{\boldsymbol\sigma}-\Lambda}_\diamond=\norm{\sigma_+-\tau_+}_1+kp\ge p+kp,$$ because $$\tr(\sigma_+-\tau_+)=1-p-1=-p.$$ Choose $\tau_+=\sigma_++p\omega$ for any density matrix $\omega$ on $\C^{r_+}$ to attain equality. Thus ~\eqref{eq:distancephysical} holds.
\end{proof}

Formula~\eqref{eq:distancephysical} imposes the inverse identity on the approximating channel. It is not a distance to all quantum channels and need not be bounded by two, since the given positive inverse may fail complete positivity. In the CPTP case, ordinary discrimination of ancillary states determines the full reference-assisted distinguishability of the corresponding encoders.

\subsection{An Explicit Optimal Simulation and Its Sampling Cost}
For an HPTP map $\Lambda$, define its signed-channel coefficient cost by
\begin{equation}\label{eq:signedcost}
\gamma(\Lambda)=\inf_{\substack{\Lambda_\pm:\ \mathrm{CPTP}\\
\Lambda=a\Lambda_+-b\Lambda_-\\ a,b\ge0, }}(a+b).
\end{equation}
Trace preservation forces $a-b=1.$ The general identity $\gamma(\Lambda)=\norm{\Lambda}_\diamond$ is established in \cite[Thm.~3]{RegulaTakagiGu}. The following explicit realization specializes that result to the inverse family and identifies the parameter that controls the cost.
\begin{corollary}[Simulation cost of a positive right inverse]\label{cor:simulationcost}
For $\Psi_{\boldsymbol\sigma}$ as above and $p=\tr\sigma_-,$
\begin{equation}\label{eq:simulationcost}
\gamma(\Psi_{\boldsymbol\sigma})=1+(k-1)p.
\end{equation}
An optimal decomposition has coefficients
\begin{equation}\label{eq:optimalcoefficients}
a=1+\frac{k-1}{2}p,\qquad b=\frac{k-1}{2}p.
\end{equation}
The channels used in this decomposition need not themselves be right inverses of $\Phi.$
\end{corollary}
\begin{proof}
For any feasible decomposition, the triangle inequality gives $\norm{\Psi_{\boldsymbol\sigma}}_\diamond\le a+b$.
By the Werner-Holevo decomposition, the transpose map $\T$ has the form
\begin{equation}\label{eq:60}\T=\frac{k+1}{2}\mathcal{W}_+-\frac{k-1}{2}\mathcal{W}_-,\end{equation} where
\[\mathcal W_\pm(X)=\frac{\operatorname{tr}(X)I_k\pm X^{\mathsf T}}{k\pm 1}\] are the Werner-Holevo channels.  Define completely positive maps $\mathcal A,\mathcal B:\M_k\longrightarrow\M_d$ by
\begin{align}
\mathcal A(X)&=U\left((X\otimes\sigma_+)\oplus
\left(\tfrac{k+1}{2}\mathcal W_+(X)\otimes\sigma_-\right)\oplus0\right)U^\dagger,\nonumber\\
\mathcal B(X)&=U\left(0\oplus
\left(\tfrac{k-1}{2}\mathcal W_-(X)\otimes\sigma_-\right)\oplus0\right)U^\dagger.
\label{eq:optimalCPparts}
\end{align}
Equation~\eqref{eq:60} implies $$\Psi_{\boldsymbol\sigma}=\mathcal A-\mathcal B.$$ Moreover, $\tr\mathcal A(X)=a\tr X$ and $\tr\mathcal B(X)=b\tr X$, with $a,b$ in~\eqref{eq:optimalcoefficients}. For $p>0$, take $\Lambda_+=\frac{\mathcal A }{a}$ and $\Lambda_-=\frac{\mathcal B}{b}.$ If $p=0,$ then $\tr\sigma_-=p=0,$ so $\Psi_{\boldsymbol\sigma}$ is CPTP. Thus the lower bound is attained.
\end{proof}

\begin{remark}  To estimate \(\operatorname{tr}[O\Psi_{\boldsymbol\sigma}(\rho)]\) for \(O=O^*\) with \(\|O\|_\infty\le 1\), select \(\Lambda_+\) or \(\Lambda_-\) with probabilities \(\frac{a}{\gamma}\) and \(\frac{b }{\gamma}\), measure $O,$ and multiply the measurement outcome by \(\gamma\) or \(-\gamma\), respectively. Here \(\gamma = 1+(k-1)p.\) The estimator is unbiased, and its second moment is at most \(\gamma^2\). So averaging over \(N_{\mathrm{samp}}\) independent trials therefore yields a variance bounded above by
\begin{equation}\label{eq:samplingvariance}
\frac{(1+(k-1)p)^2}{N_{\mathrm{samp}}}.
\end{equation}
This coefficient cost is optimal among all unbiased estimators constructed via this signed-channel sampling ansatz. Equation~\eqref{eq:samplingvariance} gives a protocol-level variance upper bound, not a fundamental sample-complexity lower bound valid for every observable or estimation strategy. This application links our inverse classification of PTP maps to quasiprobability simulation and error mitigation (\cite{RegulaTakagiGu,Temme,Takagi}). \end{remark}

\section{Illustration Examples}\label{sec:examples}

The first example shows that the exponent \(\frac{1}{2} \) in stability bound (Theorem 2) cannot be improved to any \(\alpha>\frac{1}{2}.\)

\begin{example} \label{ex:stabilitysharp}
Define the channel $\Phi:\M_3\to\M_2$ by
\begin{equation}\label{eq:sharpdecoder}
\Phi\!\begin{pmatrix}X&b\\c&z\end{pmatrix}
=X+\begin{pmatrix}z&0\\0&0\end{pmatrix}.
\end{equation}
It has the unique CPTP right inverse $\Psi_0(X)=X\oplus0.$ For $0\le\theta\le\pi/2,$ define
\begin{align} V_\theta=\begin{pmatrix}\cos\theta&0\\0&1\\\sin\theta&0\end{pmatrix}\label{eq:sharpencoder}\end{align}
Let $\Psi_\theta=\Ad_{V_\theta}.$
Then
\begin{align}
&\eps_\theta:=\norm{\Phi\circ\Psi_\theta-\mathcal{I}_2}_\diamond
=1-\cos\theta\label{eq:sharpcomposition}\\  \hbox{ and }&
\norm{\Psi_\theta-\Psi_0}_\diamond
=2\sin\theta
=2\sqrt{2\eps_\theta-\eps_\theta^2}.
\label{eq:sharpinversedistance}
\end{align}
Consequently, no local bound
\[\operatorname{dist}_\diamond(\Psi,\{\Lambda\in\mathrm{CPTP}:\Phi\circ\Lambda=\mathcal{I}_2\})
\le C\|\Phi\circ\Psi-\mathcal{I}_2\|_\diamond^\alpha\]
holds with finite $C$ for any \(\alpha>1/2. \)
\end{example}
Indeed, it is obvious that the map $\Phi$ is CPTP. Its adjoint is $$\Phi^\dagger(X)= \begin{pmatrix}X&0\\0&x_{11}\end{pmatrix},$$ where $X=\begin{pmatrix}x_{11}&x_{12}\\x_{21}&x_{22}\end{pmatrix}\in\M_2.$ Let $V\in\mathcal{V}_+(\Phi).$ Here $\mathcal{V}_+(\Phi)$ is defined by~\eqref{eq:intertwiners}. Writing $V=\binom{B}{v},$ where $B\in\M_2$ and $v\in\M_{1,2},$ we conclude from $\Phi^\dagger(X)V=VX$ that $XB=BX$ and $x_{11}v=vX$ for all $X\in\M_2.$ Then $B$ is scalar and $v=0.$ Thus the intertwiner space $\mathcal{V}_+(\Phi)$ is one-dimensional, so Corollary~\ref{cor:geometry} implies the uniqueness of the CPTP right inverse of $\Phi.$

Let $Z=\operatorname{diag}(1,-1).$ Direct evaluation yields
\begin{equation}
\Phi\circ\Psi_\theta
=\frac{1+\cos\theta}{2} \mathcal{I}_2
+\frac{1-\cos\theta}{2}\Ad_Z.
\end{equation}
Clearly,  $\norm{\Ad_Z-\mathcal{I}_2}_\diamond=2,$ with equality witnessed by $$|+\rangle\langle+|=\begin{pmatrix} \frac{1}{2}&\frac{1}{2}\\\frac{1}{2}&\frac{1}{2}\end{pmatrix}.$$ Then
$$\norm{\Phi\circ\Psi_\theta-\mathcal{I}_2}_\diamond=\norm{\frac{1-\cos\theta}{2}(\mathcal{I}_2-\Ad_Z)}_\diamond
=1-\cos\theta.$$

Since $\Psi_\theta-\Psi_0 $ is a Hermitian-preserving map, if follows from \cite[Theorem 3.51]{Watrous} that
\begin{equation}\label{eq:42}\norm{\Psi_\theta-\Psi_0}_\diamond=\max_{ |\psi\rangle\langle\psi|\in\mathcal {PS}_{4}}
 \normone{((\Psi_\theta-\Psi_0)\otimes \mathcal{I}_2)(|\psi\rangle\langle\psi|)}.\end{equation}
For any $|\psi\rangle\langle\psi|\in\mathcal {PS}_{4},$ let $\rho_{\psi}=\operatorname{tr}_2(|\psi\rangle\langle\psi|),$
\[|u_\theta\rangle=(V_\theta\otimes I_2)|\psi\rangle, \ \ \hbox{ and }\ \sigma_\theta=|u_\theta\rangle\langle u_\theta|. \]
 Particularly, $$\sigma_0=|u_0\rangle\langle u_0|=(V_0\otimes I_2)|\psi\rangle\langle\psi|(V_0^\dagger\otimes I_2),$$
so
\[\begin{array}{rcl}
\frac12\|\sigma_\theta-\sigma_0\|_1
&=&\sqrt{1-|\langle u_\theta,u_0\rangle|^2}\\&=& \sqrt{1-\big|\operatorname{tr}(\rho_\psi V_0^\dagger V_\theta)\big|^2}
\\&=&\sqrt{1-\big|\operatorname{tr}\big(\rho_\psi\operatorname{diag}(\cos\theta,1)\big)\big|^2}.
\end{array} \]
Since
\[
\big|\operatorname{tr}(\rho_\psi\operatorname{diag}(\cos\theta,1))\big|=\operatorname{tr}\big(\rho_\psi\operatorname{diag}(\cos\theta,1)\big)\ge\cos\theta,
\]
it follows that $$\|\sigma_\theta-\sigma_0\|_1 \leq 2\sin\theta$$ and equality is attained by the input $|\psi\rangle=\binom{1}{0}\otimes\binom{1}{0}.$ Using~\eqref{eq:42},
we have~\eqref{eq:sharpinversedistance}. Moreover, \[\varepsilon_\theta=\|\Phi\circ\Psi_\theta-\mathcal {I}_2\|_\diamond = 1-\cos\theta \sim \frac{\theta^2}{2},\quad \theta\to 0,\] and \[\operatorname{dist}_\diamond(\Psi_\theta,\Psi_0)=2\sin\theta \sim 2\theta.\]
Then $2\sin\theta\leq C(1-\cos\theta)^\alpha$ for all $0<\theta\le\pi/2,$ which implies $C=+\infty.$

The following  example also shows that a PTP map with a CPTP right inverse need not be CP.

\begin{example}[Scalar multiplicity spaces]\label{ex:operationalboth}
For $k\ge2$, define $\Phi:\M_{2k}\to\M_k$ by $$\Phi\bigl(\begin{pmatrix}A&B\\C&D\end{pmatrix}\bigr)=A+D^\T,$$ where $A,B,C,D\in\M_k.$ Then $\Phi$ is a PTP map. It follows from Theorem 3 that all PTP right inverses of $\Phi$ are $\Psi_p(X)=(1-p)X\oplus pX^\T$ for $0\le p\le1.$ By Theorem 1, the only CPTP right inverse of $\Phi$ is $\Psi_0(X)=X\oplus0.$ It is straightforward that
\begin{equation}
\norm{\Psi_p-\Psi_q}_\diamond=(k+1)|p-q|.
 \end{equation}  Moreover, the optimal coefficient cost $\gamma(\Psi_p)=1+(k-1)p.$
\end{example}

In the following example, we characterize all PTP right inverses of the partial trace.

\begin{example}[Partial trace and its positive right inverses]\label{ex:partialtrace}
For $\Phi=\tr_2:\M_k\otimes\M_r\to\M_k$, Theorem~\ref{thm:cpsections} implies that all right CPTP inverses of $\Phi$ is
\begin{equation}
\Psi_\sigma(X)=X\otimes\sigma,\qquad\sigma\in\cS_r.
\end{equation}
Since $\Phi$ is CP, it follows from Corollary 3 that all PTP right inverses of $\Phi=\tr_2$ are also these $\Psi_\sigma.$    This is the finite-dimensional consistent-assignment product structure discussed in \cite{Pechukas,Kupsch}.
\end{example}

In the example below, we give a PTP map that admits a PTP left inverse but no CPTP left inverse.

\begin{example}[A non-CP positive left inverse]\label{ex:leftnoncp}
Let $k\ge2$ and $\Psi_p:\M_k\to\M_{2k}$ be $\Psi_p(X)=pX\oplus(1-p)X^\T,$ where $0\le p\le1.$ Then
\begin{equation}\label{eq:78}
\mathcal{R}\begin{pmatrix}A&B\\C&D\end{pmatrix}=A+D^\T
\end{equation}
is a PTP left inverse of all $\Psi_p,$ but is not CP. If $0<p\leq1,$ then Corollary 4 implies that $\Psi_p$ has not a CPTP left inverse.  A CPTP left inverse of $\Psi_1$ is obtained by replacing $D^\T$ with $D$ in~\eqref{eq:78}.
\end{example}

The following example constructs a CPTP map that admits only HPTP left and right inverses, and neither PTP left nor PTP right inverses.

\begin{example}[Depolarization and algebraic inversion]\label{ex:depolarization}
For $d\ge2$ and $0<p<1,$ let $\mathcal N_p:\M_d\to\M_d$ be
\begin{equation}
\mathcal N_p(X)=(1-p)X+\frac{p}{d}(\tr X)I_d.
\end{equation}
It follows from \cite{RegulaTakagiGu} that $\mathcal N_p$ is an invertible (bijective) quantum channel, with HPTP inverse
\begin{equation}\label{eq:depolinverse}
\mathcal N_p^{-1}(Y)=\frac{dY-p(\tr Y)I_d}{d(1-p)}.
\end{equation}
For a rank-one projector $Q,$ the eigenvalue of $\mathcal N_p(Q)$ on its orthogonal complement is $\frac{-p}{d(1-p)}.$ Thus $\mathcal N_p^{-1}$ is not a positive map. Since $\mathcal N_p$ is invertible, $\mathcal N_p $ is no other left or right inverse.
\end{example}

While every partial trace map on a single system admits a CPTP right inverse, the weight-averaged partial trace over two systems admits only HPTP right inverses and no PTP right inverses.

\begin{example}[Weight averaged marginals]\label{ex:average}
For $d\ge2 $ and $0<p<1,$  let $\mathcal E:\M_d\otimes\M_d\to\M_d$ be
\begin{equation}
\mathcal E(Y)=p\tr_1Y+(1-p)\tr_2Y.
\end{equation}
Then $\mathcal{E}$ is CPTP. An HPTP right inverse of $\mathcal E$ is
\begin{equation}
\mathcal{R}(X)=X\otimes \frac{I_d}{d}+\frac{I_d}{d} \otimes X-(\tr X)\frac{I_d}{d} \otimes \frac{I_d}{d},
\end{equation}
since  $\tr_1\mathcal{R}(X)=\tr_2\mathcal{R}(X)=X.$ Nevertheless, $\mathcal E$ admits no PTP right inverse. Indeed, suppose that $\mathcal{D}$ is a PTP right inverse of $\mathcal{E}.$ Then for any pure state $P,$  $$p\tr_1\mathcal{D}(P)+(1-p)\tr_2\mathcal{D}(P)=P.$$ Extremality of pure states implies $$\tr_1\mathcal{D}(P)=\tr_2\mathcal{D}(P)=P.$$ Since $P$ is a pure state, it follows that $\mathcal{D}(P)=P\otimes P.$
This formula has no linear extension. Indeed, let $|\pm\rangle=\frac{|1\rangle\pm|2\rangle}{\sqrt{2}},$ then the identity $$|1\rangle\langle1|+|2\rangle\langle2|=|+\rangle\langle+|+|-\rangle\langle-|$$ yields $$\mathcal{D}(|1\rangle\langle1|)+\mathcal{D}(|2\rangle\langle2|)=\mathcal{D}(|+\rangle\langle+|)
+\mathcal{D}(|-\rangle\langle-|),$$ so $$\begin{array}{rl}&|1\rangle\langle1|\otimes|1\rangle\langle1|+|2\rangle\langle2|\otimes|2\rangle\langle2|
\\=&|+\rangle\langle+|\otimes|+\rangle\langle+|+|-\rangle\langle-|\otimes|-\rangle\langle-|.\end{array}$$
This leads to an obvious contradiction. Thus $\mathcal E$ admits no PTP right inverse.  \end{example}

\begin{table*}[t]
\centering
\caption{Existence criteria for a PTP map $\Phi:\M_d\to\M_k.$} For the last two rows, the multiplicities are those of Sections~\ref{sec:cpsections} and~\ref{sec:positivesections}; for $k=1,$ take $r_+=d$ and $r_-=0$.
\label{tab:summary}
\begin{tabular}{lll}
\toprule
Inverse identity & Required inverse class & Necessary and sufficient condition\\
\midrule
$\mathcal{R}\circ\Phi=\mathcal{I}_d$ & $\mathcal{R}$ is an HPTP left inverse of $\Phi$\ \ \ & $\Phi$ is injective\\
$\mathcal{R}\circ\Phi=\mathcal{I}_d$ & $\mathcal{R}$ is a PTP left inverse of $\Phi$ \ \ \ & $\Phi$ is a stochastic isometry\\
$\mathcal{R}\circ\Phi=\mathcal{I}_d$ & $\mathcal{R}$ is a CPTP left inverse of $\Phi$\ \ \ \ & $\Phi$ is a CP stochastic isometry\\
$\Phi\circ\Psi=\mathcal{I}_k$ & $\Psi$ is an HPTP right inverse of $\Phi$ \ \ \ \  & $\Phi$ is surjective\\
$\Phi\circ\Psi=\mathcal{I}_k$ & $\Psi$ is a PTP right inverse of $\Phi$\ \ \ \ & $r_++r_->0$\\
$\Phi\circ\Psi=\mathcal{I}_k$ & $\Psi$ is a CPTP right inverse of $\Phi$\ \ \ \  & $r_+>0$\\
\bottomrule
\end{tabular}
\end{table*}

\section{Further Applications}\label{sec:applications}
\subsection{Exact Error Correction and Positive Recovery}
Let \(\mathcal{N}(X)=\sum_{i}E_{i}XE_{i}^{\dagger}\) be a noise channel, and let \(V:\mathbb{C}^{\ell}\to\mathbb{C}^{d}\) be an isometry onto a code subspace of \(\mathbb{C}^{d}\). The effective channel is then \(\mathcal{F}=\mathcal{N}\circ\operatorname{Ad}_{V}\). By Corollary~\ref{cor:positiveCPleft},
\begin{equation}\label{eq:positivecorrection}
\begin{split}
\mathcal{F}\text{ has a PTP left inverse}\quad\Longleftrightarrow\\
\mathcal{F}\text{ has a CPTP left inverse}.
\end{split}
\end{equation}
The Knill-Laflamme criterion states that this is equivalent to \cite{KnillLaflamme}
\begin{equation}\label{eq:KL}
V^\dagger E_i^\dagger E_jV=\lambda_{ij}I_\ell\qquad\forall i,j.
\end{equation}
Thus replacing physical recovery by positive TP recovery does not enlarge the class of perfectly correctable full quantum codes. This statement concerns existence; Example~\ref{ex:leftnoncp} shows why it is false for a specified recovery map.

\subsection{Discrimination and Entangled Inputs}
For a quantum channel $\mathcal{E},$ Theorem~\ref{thm:leftexistence} and Corollary~\ref{cor:positiveCPleft} imply that exact recovery on all states is equivalent to preservation of $\norm{H}_1$ for all Hermitian $H.$ For binary discrimination of states \(\rho,\sigma\) with prior $p,$ the optimal success probability is \cite{Helstrom}
\begin{equation}\label{eq:helstrom}
P_{\mathrm{succ}}=\tfrac12\bigl(1+\lVert p\rho-(1-p)\sigma\rVert_1\bigr).
\end{equation}
Therefore, a quantum channel is exactly recoverable on the full state space if and only if every such discrimination probability is preserved for every prior. To see the converse directly, decompose an arbitrary Hermitian $H$ into its positive and negative parts and normalize their traces to obtain the expression in~\eqref{eq:helstrom}.

\subsection{Optimizing an Encoder for a Fixed Decoder}
Suppose $\Phi$ has multiplicity $r>0$ as in Theorem~\ref{thm:cpsections}. Consider minimizing the expected physical cost $G=G^\dagger\in\M_d$ for a fixed input $\rho.$ Let $W=U|_{\C^k\otimes\C^r},$ where $U$ is the same unitary in Theorem~\ref{thm:cpsections}. Define by
\begin{equation}
H_\rho=\tr_{1}\!\left(
(\rho^{1/2}\otimes I_r)W^\dagger GW
(\rho^{1/2}\otimes I_r)\right).
\end{equation}
Since $\Psi_\sigma(\rho)=U((\rho\otimes\sigma)\oplus0)U^\dag,$ it follows that
\begin{equation}\begin{array}{rcl}
&&\tr(G\Psi_\sigma(\rho))\\&=&\tr(GU[(\rho\otimes\sigma)\oplus0]U^\dag)
\\&=&\tr(GW(\rho\otimes\sigma)W^\dag)\\&=&\tr\big((\rho^{1/2}\otimes I_r)W^\dag GW(\rho^{1/2}\otimes I_r)(I_k\otimes \sigma)\big)\\&=&\tr(H_\rho\sigma).\end{array}
\end{equation}
Thus the minimum over all CPTP encoders compatible with $\Phi$ is $\lambda_{\min}(H_\rho)$ (the minimum-eigenvalue of $H_\rho),$ achieved by a pure ancillary state in a minimum-eigenvalue eigenspace. Thus linear encoder optimization reduces to an eigenvalue problem on the multiplicity space.

\subsection{Universal No-Broadcasting}
Suppose that $\Phi:\M_k\to\M_k\otimes\M_k$ is a positive map. By Corollary 3,
if $\tr_2\circ\Phi=\mathcal{I}_k,$ then $\Phi$ is CPTP. Theorem~\ref{thm:cpsections} yields that there exists a  quantum state $\sigma\in \mathcal{S}_k$ such that $\Phi(X)=X\otimes\sigma.$  Thus $\tr_1[\Phi(\rho)]=\sigma$ is independent of quantum states $\rho,$ so for $k\ge2$ it cannot also satisfy $\tr_1\circ\Phi=\mathcal{I}_k.$ This recovers the no-broadcasting theorem for the full quantum state space. In particular, we show that universal broadcasting on the quantum state space remains impossible when the broadcasting map is required only to be positive, rather than completely positive. The more general no-broadcasting theorem concerns specified families of noncommuting states \cite{Barnum}; recovering a state within such a family is a different problem from constructing a right inverse of a map defined on the full matrix algebra.

\section{Conclusion}\label{sec:conclusion}

We have characterized the structure and the explicit form of the CPTP, PTP and HPTP right and left inverses of a fixed PTP map, and have explored the connections among these inverses. Some of the main results have been summarized in Table $1.$ Using the spectral gap of the intertwining constraints, we have converted a small composition error into a constructive bound on the distance to an exact CPTP right inverse of the PTP map. We have further evaluated the diamond distance and the signed-channel cost over the entire family of positive inverses.

We have shown that the stability constant is governed by the chosen family of projections and by the smallest positive eigenvalue of its normalized constraint operator. Optimizing this family, improving the dimension dependence, and treating perturbations of the decoder are natural directions for further work. Any extension to infinite-dimensional spaces requires additional closed-range or spectral assumptions, none of which follows from the finite-dimensional result.

 \vskip 0.3cm

\noindent {\bf Acknowledgments}. We are grateful to Professors Shunlong Luo and Nan Li for valuable comments on an earlier draft. We acknowledge that OpenAI was used to explore proof strategies and to assist in the preparation of the manuscript. The authors have reviewed and verified all AI-assisted arguments and takes full responsibility for the correctness of all results and proofs presented in the manuscript.


\bibliographystyle{amsplain}

\end{document}